\documentclass[pdflatex,sn-nature]{sn-jnl}

\usepackage{graphicx}%
\usepackage{multirow}%
\usepackage{amsmath,amssymb,amsfonts}%
\usepackage{amsthm}%
\usepackage{mathrsfs}%
\usepackage[title]{appendix}%
\usepackage{xcolor}%
\usepackage{textcomp}%
\usepackage{manyfoot}%
\usepackage{booktabs}%
\usepackage{algorithm}%
\usepackage{algorithmicx}%
\usepackage{algpseudocode}%
\usepackage{listings}%

\theoremstyle{thmstyleone}%
\theoremstyle{thmstyletwo}%

\theoremstyle{thmstylethree}%

\begin{document}

\title[Faster community notes responses to conspiracy-related claims]{Faster community notes responses to conspiracy-related claims in Japan}


\author*[1]{\fnm{Masaki} \sur{Chujyo}}\email{mchujyo@g.ecc.u-tokyo.ac.jp}

\author[1]{\fnm{Koki} \sur{Ota}}\email{koki@torilab.net}

\author[1]{\fnm{Fujio} \sur{Toriumi}}\email{tori@sys.t.u-tokyo.ac.jp}

\affil*[1]{\orgdiv{Department of Systems Innovation, School of Engineering}, \orgname{The University of Tokyo}, \orgaddress{\street{7-3-1 Hongo, Bunkyo-ku}, \city{Tokyo}, \postcode{113-8656}, \country{Japan}}}


\abstract{Community Notes provides a collaborative approach to addressing misinformation, yet its responsiveness to conspiracy-related claims remains insufficiently understood. Using 169,909 Japanese-language Community Notes, we investigate response times to conspiracy-related claims about earthquakes and vaccines. Among posts receiving their first note within 30 days, the median time from post publication to first-note creation is 3.73 hours for earthquake-related claims and 7.20 hours for vaccine-related claims, compared with 14.40 hours for other topics. Among posts with complete 30-day follow-up, the proportions with an observed initial Helpful event are also higher in both groups. Furthermore, posting and note-writing activities are more concentrated, and previously cited information sources are more frequently reused. Repeated poster--note author relationships are associated with shorter first-note creation delays, with stronger associations for earthquake- and vaccine-related claims than for other topics. These findings suggest that rapid responses to conspiracy-related claims may be accompanied by recurrent patterns of corrective activity, offering insights into improving the timeliness of community-based fact-checking.}



\maketitle

\section{Introduction}
The spread of false and misleading information on social media has become an important issue for the reliability of the information environment and decision-making in society \cite{del2016spreading,Lazer2018FakeNews,wu2019misinformation,kozyreva2024toolbox}. A study of news shared on Twitter reported that false news tends to spread faster and more widely than true news \cite{Vosoughi2018Spread}. False and misleading information can also affect people's perceptions and judgments, and its influence may persist even after corrections are provided \cite{Ecker2022Misinformation}. Repeated exposure to false and misleading information and delays in providing corrections may also reduce the effectiveness of corrections \cite{WalterTukachinsky2020Correction}. Therefore, addressing false and misleading information requires not only verifying the accuracy of information but also providing reliable corrections in a timely manner.

One approach to addressing false and misleading information is crowdsourced correction, in which users participate in the correction process rather than relying on experts. Among such approaches, Community Notes on X (formerly Twitter) has attracted particular attention \cite{allen2022birds,prollochs2022community,saeed2022crowdsourced,drolsbach2023diffusion,borenstein2025can,renault2025republicans,de2025supernotes,vraga2025understanding,lloyd2026beyond,chuai2026consensus,razuvayevskaya2026truth,bobek2026community}. In Community Notes, contributors provide additional context for potentially misleading posts, and other contributors rate the helpfulness of the notes. Rather than relying on a simple majority vote, the system determines the helpfulness of a note based on agreement among contributors with different past rating patterns. Previous research has shown that explanations provided by Community Notes are more trusted than simple misinformation warnings \cite{Drolsbach2024Trust}. The display of notes rated Helpful has also been reported to reduce the spread of and engagement with false and misleading information \cite{Slaughter2025CommunityNotes,Chuai2026CommunityNotes}. Furthermore, it has been shown to encourage original posters to voluntarily delete their posts \cite{Gao2025Crowdchecking}.

The time required for notes to be written and displayed is also important for understanding the effectiveness of Community Notes. Studies examining the effects of Community Notes have suggested that notes may not be displayed in time to curb the early spread of posts \cite{chuai2024did,Chuai2026CommunityNotes}. Differences between Community Notes and conversational fact-checking have also been reported in terms of the posts they address and their response times \cite{Pilarski2024Snoping}. These findings highlight the need to examine not only whether notes receive a Helpful rating but also the temporal process from the original post to note creation and subsequently to Helpful status.

Furthermore, the response of Community Notes depends on agreement among contributors. While requiring agreement among contributors with different rating patterns can reduce one-sided evaluations, it may also make agreement more difficult for politically divisive content. Previous studies of Community Notes have shown that contributors' political positions are strongly associated with their evaluations of posts and notes \cite{allen2022birds,fraxanet2024unpacking}. A cross-country study has also reported that notes addressing politically polarized content are less likely to reach Helpful status \cite{BouchaudRamaciotti2026}. Moreover, even notes that once reached Helpful status may subsequently lose that status \cite{chuai2026consensus}. Thus, the content of the claims being addressed and the patterns of disagreement among contributors are related to both the attainment and stability of Helpful status.

In this context, we focus on conspiracy-related and pseudoscientific claims. For such claims, widely accepted scientific evidence may provide a common basis for evaluation among contributors with different rating patterns. Indeed, a cross-country study of Community Notes has reported cases in which notes addressing posts from conspiracy-related accounts were particularly likely to reach Helpful status \cite{BouchaudRamaciotti2026}. However, the response times and patterns of corrective activity associated with such claims remain poorly understood.

Conspiracy theories have been studied as explanations that attribute major events to secret plots by powerful groups and have been linked to social crises and uncertainty \cite{Douglas2017Conspiracy,vanProoijenDouglas2017Crisis}. Vaccine-related conspiracy narratives are a major type of public health misinformation and have been an ongoing subject of discussion on social media \cite{Skafle2022VaccineReview,Erokhin2022COVIDConspiracies}. Their associations with vaccine hesitancy and political and social divisions have also been reported \cite{Pertwee2022Uncertainty,Jennings2021VaccineHesitancy,Loomba2021VaccineMisinformation,RomerJamieson2022ConspiratorialThinking}. Studies of vaccine-related Community Notes have examined the content and scientific accuracy of notes, as well as the reliability of their cited sources \cite{Allen2024VaccineNotes}.

Regarding earthquakes, conspiracy-related claims about artificially induced earthquakes, as well as false and misleading information about earthquake predictions without scientific evidence, have been observed on social media in Japan and elsewhere \cite{ErokhinKomendantova2023Bots,erokhin2024earthquake,Dallo2023EarthquakeMisinformation}. In Japan, where earthquakes are frequent, previous studies have identified earthquake-related false and misleading information, including artificial earthquake claims, on social media and among posts addressed by Community Notes \cite{Lim2024ArtificialEarthquake,ChujyoEtAl2025Noto}.

In this study, we analyze Japanese-language Community Notes to examine response times and patterns of corrective activity in addressing conspiracy-related claims about earthquakes and vaccines. Specifically, we measure the time from post publication to first-note creation and subsequently to the first observed Helpful status, and compare response times across topics and between these claims and other content within the same topics. We also examine the concentration of posting and note-writing activity, the reuse of cited sources, and repeated relationships between posters and note authors. In particular, by examining whether repeated relationships are associated with shorter first-note creation delays, this study links the temporal and structural characteristics of community-based correction.

\section{Data and Methods}

\subsection*{Community Notes dataset}

When a Community Note is first created, it is assigned the Needs More Ratings (NMR) status. Based on subsequent ratings, the note may reach Helpful or Not Helpful status. Helpful status is determined by an algorithm that emphasizes agreement among contributors with different past rating patterns. Eligible notes with Helpful status are displayed on the corresponding posts.

To ensure transparency and enable external verification, Community Notes publicly releases data on notes and ratings. In this study, we used data provided through the official Community Notes data download page\footnote{\url{https://communitynotes.x.com/guide/en/under-the-hood/download-data}}. The publicly available datasets include Notes, which contains note texts and creation times; Ratings, which contains individual contributors' ratings of notes; and Note Status History, which contains information on note statuses and the timing of status changes. Because this study focuses on the temporal process from note creation to Helpful status, we mainly used Notes and Note Status History.

To limit our analysis to Japanese-language Community Notes, we identified the language of each note using the Python library \texttt{langdetect}. We extracted notes classified as Japanese (\texttt{ja}) and merged them with their corresponding status histories. As a result, we obtained 169,909 Japanese-language notes created between February 22, 2023, and September 6, 2025. These notes corresponded to 132,602 unique original tweets and were written by 16,441 unique note authors. Note that language-based selection was based on the text of the notes and did not restrict users by their country of residence or nationality.

For each note, we obtained the note ID, note author ID, creation time, associated tweet ID, note text, and cited URLs. From Note Status History, we also obtained the time at which the note first received a status other than NMR (\texttt{timestampMillisOfFirstNonNMRStatus}) and the corresponding status (\texttt{firstNonNMRStatus}). Status history information was available for 161,056 notes, of which 36,192 had reached a first non-NMR status. Among these, 29,689 received Helpful status and 6,503 received Not Helpful status. We used this information to analyze the evaluation process following note creation.

Furthermore, to obtain the text, posting time, and author information of the original tweets addressed by the notes, we collected tweet information through an API using the tweet IDs included in the Community Notes data. The collected information included tweet IDs, tweet texts, posting times, author IDs, and follower counts. By merging the datasets using the associated tweet IDs, we obtained information on 97,504 original tweets, of which 97,502 had available posting times. Original tweet information was available for 125,929 notes, accounting for 74.1\% of all notes. Among the original tweets for which information was available, we identified 28,177 unique original posters.

\subsection*{Topic classification: Earthquakes and vaccines}

To examine how the response times of Community Notes vary with post content, we classified the claims addressed by notes into earthquake-related, vaccine-related, and other topics. The aim of this study is not to independently assess the veracity of individual posts but to compare the response processes of Community Notes across different types of claims.

We further divided earthquake-related and vaccine-related content into two categories for each topic. For earthquake-related content, claims involving artificial earthquakes, earthquake prophecies, or predictions were classified as \texttt{earthquake\_claim}, while other general earthquake-related content was classified as \texttt{earthquake\_other}. For vaccine-related content, claims about vaccine safety or adverse health effects with limited scientific evidence, as well as content expressing explicit opposition to vaccination, were classified as \texttt{vaccine\_claim}. Other general vaccine-related content was classified as \texttt{vaccine\_other}. Content that did not fall into any of these categories was classified as \texttt{other}, and content that could not be reliably classified based on the available information was classified as \texttt{uncertain}.

Throughout this study, we use the term conspiracy-related claims in a broad operational sense to refer to content classified as \texttt{earthquake\_claim} or \texttt{vaccine\_claim}. This definition encompasses not only conspiracy theories in the strict sense but also pseudoscientific claims, claims with limited scientific support, and explicit opposition to vaccination. It does not imply that all such claims constitute conspiracy theories.

To apply this classification to a large-scale dataset, we performed automated classification using a large language model (LLM). For each note, we provided the model with the note text and, when available, the text of the associated original tweet, and classified the note into one of the six categories described above. When the original tweet text was unavailable, classification was based solely on the note text. We used GPT-6 Luna for classification and obtained classification results for all 169,909 notes. As a result, 5,109 notes were classified as \texttt{earthquake\_claim}, 11,597 as \texttt{vaccine\_claim}, and 135,315 as \texttt{other}. The remaining 17,888 notes contained other content related to either topic or were classified as uncertain. The prompt used for the LLM-based classification is provided in the Supplementary Information.

In the main comparisons, we used three groups: \texttt{earthquake\_claim}, \texttt{vaccine\_claim}, and \texttt{other}, hereafter referred to as Earthquake, Vaccine, and Other, respectively. Although \texttt{earthquake\_other} and \texttt{vaccine\_other} are related to the topics of interest, they were excluded from the main comparisons because they did not contain the types of claims on which this study focuses. Notes classified as \texttt{uncertain} were also excluded because of classification uncertainty.

To distinguish differences associated with the topics themselves from those associated with the types of claims, we conducted within-topic comparisons. Specifically, we compared earthquake claim with earthquake other and vaccine claim with vaccine other. The category of each tweet was determined by the classification label of the first note written for that tweet.

To evaluate the validity of the LLM-based classification, we manually annotated 120 notes. The evaluation sample consisted of 40 randomly selected notes, 40 notes sampled from candidates containing earthquake-related content, and 40 notes sampled from candidates containing vaccine-related content. Two annotators independently classified each note, and disagreements were resolved through adjudication to establish ground-truth labels for evaluation. The inter-annotator agreement was 86.7\%, with a Cohen's $\kappa$ of 0.822. Comparing the LLM-based classification with the manually annotated ground-truth labels yielded an accuracy of 0.875 and a macro-F1 score of 0.862. These results indicate that the LLM-based classification was generally consistent with human judgments in our evaluation sample.

\subsection*{Response time measurement and statistical analysis}

To evaluate the response times of Community Notes, we measured the time from the posting of an original tweet to note creation and Helpful status. For each tweet $i$, let $t_i^T$ denote the time at which the original tweet was posted, $t_i^N$ the time at which the first note was created, and $t_i^H$ the time at which Helpful status was first observed. Here, $t_i^N$ is the earliest creation time among all notes associated with the tweet. In contrast, $t_i^H$ is defined as the earliest time at which a note associated with the tweet received Helpful status as its first non-NMR status. Thus, the first note created and the first note to reach Helpful status do not necessarily correspond to the same note.

Based on these times, we define three response time measures:
\begin{align}
\Delta t_i^{TN} &= t_i^N-t_i^T,\\
\Delta t_i^{NH} &= t_i^H-t_i^N,\\
\Delta t_i^{TH} &= t_i^H-t_i^T.
\end{align}
Here, $\Delta t_i^{TN}$ represents the time from the original tweet to the creation of the first note, $\Delta t_i^{NH}$ represents the time from the creation of the first note to the first observed Helpful status, and $\Delta t_i^{TH}$ represents the time from the original tweet to the first observed Helpful status. These measures satisfy the relationship $\Delta t_i^{TH}=\Delta t_i^{TN}+\Delta t_i^{NH}$.

In the response time analysis, we included tweets for which the original posting time was available and the first note was created within 30 days of posting. For the analyses of $\Delta t_i^{NH}$ and $\Delta t_i^{TH}$, we further restricted the sample to tweets for which the first Helpful event was observed. Therefore, the response time measures related to Helpful status are conditional on the observation of the corresponding Helpful event during the observation period.

We separately calculated the proportion of tweets for which a first Helpful event was observed within 30 days of posting. Let $T_{\mathrm{end}}$ denote the end of the observation period. Among tweets for which the first note was created within 30 days of posting, we included those satisfying $t_i^T+30\,\mathrm{days}\leq T_{\mathrm{end}}$. For each tweet, we defined $H_i(30)=1$ if $0\leq t_i^H-t_i^T\leq 30\,\mathrm{days}$ and $H_i(30)=0$ otherwise. The proportion of tweets with an observed Helpful event in group $g$ was defined as
\begin{equation}
 p_{H,30}^{(g)}=\frac{1}{n_{30,g}}\sum_{i\in\mathcal{C}_{30,g}} H_i(30),
\end{equation}
where $\mathcal{C}_{30,g}$ is the set of tweets in group $g$ satisfying the above conditions, and $n_{30,g}$ is the number of tweets in this set. This ensured a consistent 30-day follow-up period after posting across groups. Note that the denominator and the event observation window may differ from those used to obtain the number of observed Helpful events, $n_H$, in the response time analysis. We compared these proportions descriptively and did not perform hypothesis tests for between-group differences in the main analysis. In the within-topic comparisons, we also compared the proportions of tweets with observed Helpful events and the median response times using tweets that satisfied the same follow-up conditions. For these comparisons, response times related to Helpful status were calculated only for tweets for which the corresponding event was observed within 30 days of posting.

Based on the publicly available status histories, we used the time at which a note received Helpful status as its first non-NMR status as a proxy for the time at which Helpful status was reached. Therefore, cases in which a note initially received Not Helpful status and subsequently changed to Helpful status were not captured by this measure. Moreover, this measure does not capture the actual time at which a note was displayed on the original post or the time at which readers' perceptions changed in response to the correction. Because the Community Notes rating algorithm is continuously updated, our results reflect the actual operation of the system during the study period and may differ from the outcomes produced by the current rating algorithm.

To examine differences in mean response times between groups, we performed pairwise Welch's $t$-tests for each of the three response time measures. All comparisons were restricted to tweets with an observed initial Helpful event, ensuring that the three response time measures were compared using the same set of tweets within each group. We applied the Holm correction for multiple testing across the nine comparisons.

To further account for differences in posting times and the characteristics of original posters, we performed a linear regression analysis with the time from the original tweet to the creation of the first note, $\Delta t_i^{TN}$, as the dependent variable. To account for the skewed distribution of response times, we applied the transformation $\log(1+\Delta t_i^{TN})$, where $\Delta t_i^{TN}$ was measured in hours. The regression model was defined as
\begin{align}
\log(1+\Delta t_i^{TN})
=&\ \beta_0
+\beta_E I_i^E
+\beta_V I_i^V
+\gamma_{m(i)}
\nonumber\\
&+\theta_1\log(1+F_i)
+\theta_2\log(1+P_i)
+\epsilon_i,
\end{align}
where $I_i^E$ and $I_i^V$ are indicator variables for the Earthquake and Vaccine groups, respectively, with Other as the reference category. Here, $\gamma_{m(i)}$ represents fixed effects for the posting month of the original tweet, $F_i$ is the number of followers of the original poster, and $P_i$ is the number of previous tweets by the same poster that had received Community Notes by the time tweet $i$ was posted. In addition to the group indicators, we estimated two models: one including only posting-month fixed effects and another additionally including the characteristics of original posters. Standard errors were clustered at the original poster level.

\subsection*{Participant concentration and evidence reuse}

To examine patterns of participant activity in Community Notes, we analyzed the concentration of activity among original posters and note authors. For original posters, we used the number of tweets posted by each user as the measure of activity. For note authors, we used the number of notes written by each user. The category of each tweet was determined by the classification of its first note, whereas the analysis of note authors was based on the classification of each individual note.

The concentration of participant activity in each group $g$ was measured using the Herfindahl--Hirschman Index (HHI):
\begin{equation}
H_g=\sum_{u\in U_g}
\left(
\frac{n_{u,g}}
{\sum_{v\in U_g}n_{v,g}}
\right)^2,
\end{equation}
where $U_g$ is the set of users who participated in activities in group $g$, and $n_{u,g}$ is the number of activities by user $u$. A higher HHI indicates that activity is more concentrated among a small number of participants.

To reduce the influence of differences in the number of observations across groups, we randomly sampled 1,000 events from each group without replacement and calculated the HHI. This procedure was repeated 200 times separately for original posters and note authors. We compared the mean and distribution of the HHI values obtained through resampling.

We next analyzed the characteristics of information sources used in Community Notes. Previous studies have reported that citations of external information sources are associated with Helpful ratings and that Community Notes makes use of professional fact-checking sources \cite{SolovevProellochs2025,borenstein2025can}. In this study, we focused on the concentration of citations and the reuse of previously cited information sources.

URLs included in each note were extracted from the URL information and the note text and normalized by processing hostnames, tracking parameters, and other URL components. Shortened URLs were expanded where possible using previously collected redirect information, and those that could not be expanded were excluded. Multiple occurrences of the same URL within a note were treated as a single citation. To measure citation concentration, we calculated the proportion of all URL citations accounted for by the most frequently cited URL within each topic group.

To examine the reuse of existing information sources, we further investigated the citation history of URLs included in the first note written for each tweet. A URL was considered previously cited if it had been cited in another note before the posting time of the original tweet. Citation histories were constructed from all observed notes, regardless of their classification categories.

Based on the presence of previous citations and the identity of the note authors who had cited the URLs, we classified each note into one of the following four categories:
\begin{itemize}
    \item \textit{New}:
    None of the cited URLs had been cited previously.
    \item \textit{Self-only}:
    Previous citations were made only by the note author.
    \item \textit{Others-only}:
    Previous citations were made only by other note authors.
    \item \textit{Both}:
    Previous citations were made by both the note author and other note authors.
\end{itemize}
For notes citing multiple URLs, the \textit{Both} category may also include cases in which the note author and other note authors had previously cited different URLs. Notes without usable URLs or with missing information required to identify previous citations were excluded from the calculation of the proportions of these four categories.

Using these measures, we compared the concentration of participant activity, the concentration of citations, and the reuse of existing information sources across the Earthquake, Vaccine, and Other groups.

\subsection*{Repeated relationships between posters and note authors}

To examine repeated relationships between original posters and note authors, we treated each tweet and its first note as a single observation. Let $p_i$ denote the original poster of tweet $i$ and $w_i$ the author of its first note. A poster was considered previously addressed if another tweet by the same poster had received its first note before the posting time $t_i^T$ of the focal tweet. If the author of that earlier note was also $w_i$, the poster--note author pair was considered a repeated pair. Specifically,
\begin{align}
 A_i &= \mathbf{1}\{\exists j: p_j=p_i,\ t_j^N<t_i^T\},\\
 R_i &= \mathbf{1}\{\exists j: p_j=p_i,\ w_j=w_i,\ t_j^N<t_i^T\}.
\end{align}
To identify previous relationships, we considered only first notes that had already been created before the focal tweet was posted. The historical records were constructed using tweets in the three main groups for which posting times and participant IDs were available and the first note was created within 30 days of posting. Previous relationships were identified across all three groups rather than being restricted to the same group. Therefore, the repeated relationships measured here are based on the observable history and do not cover the complete history of note creation.

The repeated-pair rate in group $g$ was defined as the proportion of tweets with $R_i=1$ among those with $A_i=1$. We also calculated the probability that two distinct tweets posted by the same user within the same group received their first notes from the same note author. To examine whether these observed values exceeded the levels expected from differences in participant activity, we used a permutation-based null model. Specifically, we stratified observations by topic group and the posting month of the original tweet and randomly shuffled the IDs of first-note authors within each stratum. This procedure preserved the original poster, posting time, and note creation time of each observation, as well as the number of notes written by each author within each stratum. We performed 200 permutations and compared the observed values of each measure with their null distributions. The one-sided empirical $p$-value was calculated as $(1+B_{\geq})/(B+1)$, where $B_{\geq}$ is the number of permutations in which the null model value was greater than or equal to the observed value and $B=200$ is the total number of permutations.

We further examined the association between repeated relationships and note creation times. Restricting the analysis to posters who had previously received at least one first note ($A_i=1$), we compared the median values of $\Delta t_i^{TN}$ between notes written by authors who had not previously addressed the same poster ($R_i=0$) and those written by authors who had previously addressed the same poster ($R_i=1$). This comparison was restricted to tweets with a full 30-day follow-up period after posting. The uncertainty in the difference between medians was assessed using 1,000 cluster bootstrap replicates, with original posters as the resampling units. For the regression analysis, we used $\log(1+\Delta t_i^{TN})$ as the dependent variable and estimated the following model separately for each topic group $g$:
\begin{align}
\log(1+\Delta t_i^{TN})
=&\ \alpha_g+\beta_g R_i+\gamma_{g,m(i)}\nonumber\\
&+\theta_{P,g}\log(1+C_i^P)
 +\theta_{W,g}\log(1+C_i^W)+\epsilon_i.
\label{eq9}
\end{align}
Here, $\gamma_{g,m(i)}$ represents posting-month fixed effects, $C_i^P$ is the number of first notes written on tweets by the same poster before the posting time of the focal tweet, and $C_i^W$ is the number of first notes written by the focal note author before that same time. Both variables were calculated from the same observable history of first notes used in the repeated-pair analysis. A negative value of $\beta_g$ indicates that repeated pairs are associated with shorter response times even after accounting for these factors. We also estimated a pooled regression model including interaction terms between the topic indicators, with Other as the reference category, and the repeated-pair indicator to examine whether the strength of this association differed across topics. Standard errors were clustered at the original poster level. The Holm correction was applied separately to the $p$-values of the three repeated-pair coefficients in the topic-specific models and the two interaction coefficients in the pooled model. These analyses examine associations based on observational data and do not estimate the causal effect of repeated relationships.

\section{Results}

\subsection*{Response times across topics}

We first compared the proportions of tweets for which Helpful status was observed across topics. Among tweets for which the first note was created within 30 days of posting and a full 30-day follow-up period was available, the proportions of tweets with an initial Helpful event within 30 days of posting were 33.3\% for Earthquake, 29.3\% for Vaccine, and 16.9\% for Other (Table~\ref{tab:response_time_summary}). Helpful status was observed more frequently in Earthquake and Vaccine than in Other.

\begin{table*}[!t]
\centering
\caption{Sample sizes, observed Helpful attainment rates, and median response times by topic. $n_{T\to N}$ denotes tweets with a first note within 30 days, and $n_H$ denotes tweets with an observed initial Helpful event. $n_{30}$ is the subset with complete 30-day follow-up, and $p_{H,30}$ is the percentage with an observed initial Helpful event within 30 days of tweet publication. The $T\!\to\!N$ median uses all eligible tweets, whereas the $N\!\to\!H$ and $T\!\to\!H$ medians are conditional on an observed initial Helpful event. Time is measured in hours.}
\label{tab:response_time_summary}
\begin{tabular}{l|rr|rr|rrr}
\hline
Topic
& $n_{T\to N}$
& $n_H$
& $n_{30}$
& $p_{H,30}$ (\%)
& $\Delta t^{TN}$
& $\Delta t^{NH}$
& $\Delta t^{TH}$ \\
\hline
Earthquake & 3,080 & 1,022 & 3,021 & 33.3 & 3.73 & 8.64 & 11.78 \\
Vaccine    & 9,024 & 2,639 & 8,835 & 29.3 & 7.20 & 8.14 & 15.03 \\
Other      & 74,379 & 12,498 & 70,505 & 16.9 & 14.40 & 9.02 & 22.89 \\
\hline
\end{tabular}%
\end{table*}

\begin{figure}[!t]
    \centering
    \includegraphics[width=\textwidth]{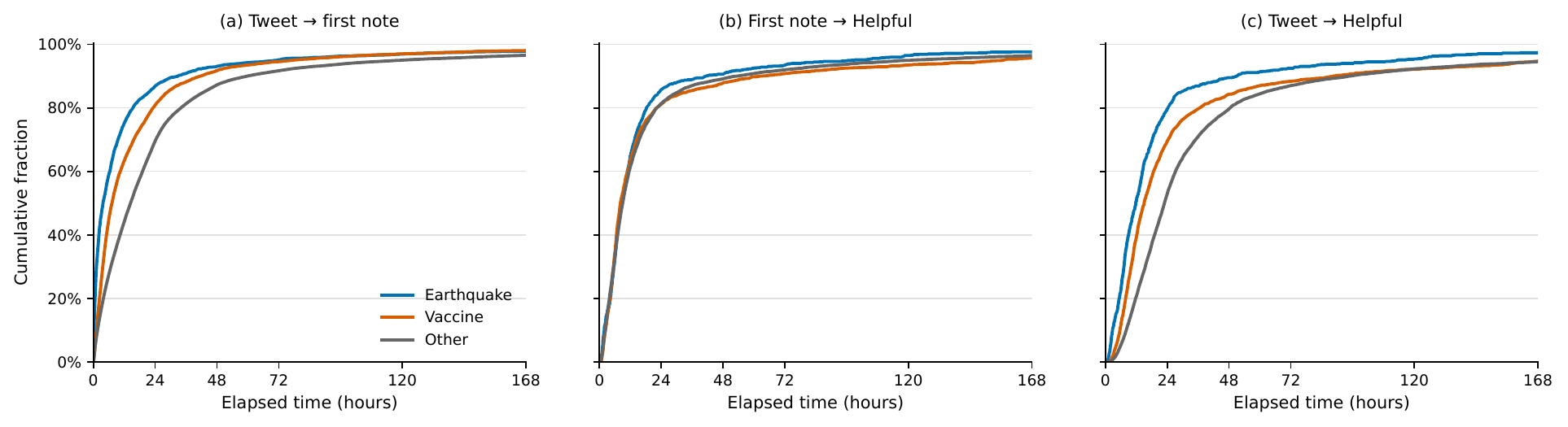}
    \caption{Cumulative distributions of response times by topic: (a) tweet to first note; (b) first note to observed initial Helpful; and (c) tweet to observed initial Helpful. Panel (a) includes all eligible tweets with a first note; panels (b) and (c) include only tweets with an observed initial Helpful event. Curves are displayed up to 168 hours without renormalizing the full-sample ECDF.}
    \label{fig:three_stage_ecdf}
\end{figure}

We next compared the response times across the three groups. The analysis included 86,483 tweets for which the posting time was available and the first note was created within 30 days of posting. These consisted of 3,080 tweets in Earthquake, 9,024 in Vaccine, and 74,379 in Other. The median times from posting to first note creation were 3.73, 7.20, and 14.40 hours, respectively, with shorter times in both Earthquake and Vaccine than in Other (Table~\ref{tab:response_time_summary}). Similar differences were observed in the cumulative distributions of response times (Fig.~\ref{fig:three_stage_ecdf}a).

For response times involving Helpful status, we restricted the analysis to tweets with an observed initial Helpful event. The sample consisted of 1,022 tweets in Earthquake, 2,639 in Vaccine, and 12,498 in Other. The median times from posting to the first observed Helpful status were 11.78 hours for Earthquake, 15.03 hours for Vaccine, and 22.89 hours for Other (Fig.~\ref{fig:three_stage_ecdf}c). In contrast, the median times from first note creation to the first observed Helpful status were relatively similar across groups, at 8.64, 8.14, and 9.02 hours, respectively (Fig.~\ref{fig:three_stage_ecdf}b).

\begin{figure}[!t]
    \centering
    \includegraphics[width=.8\linewidth]{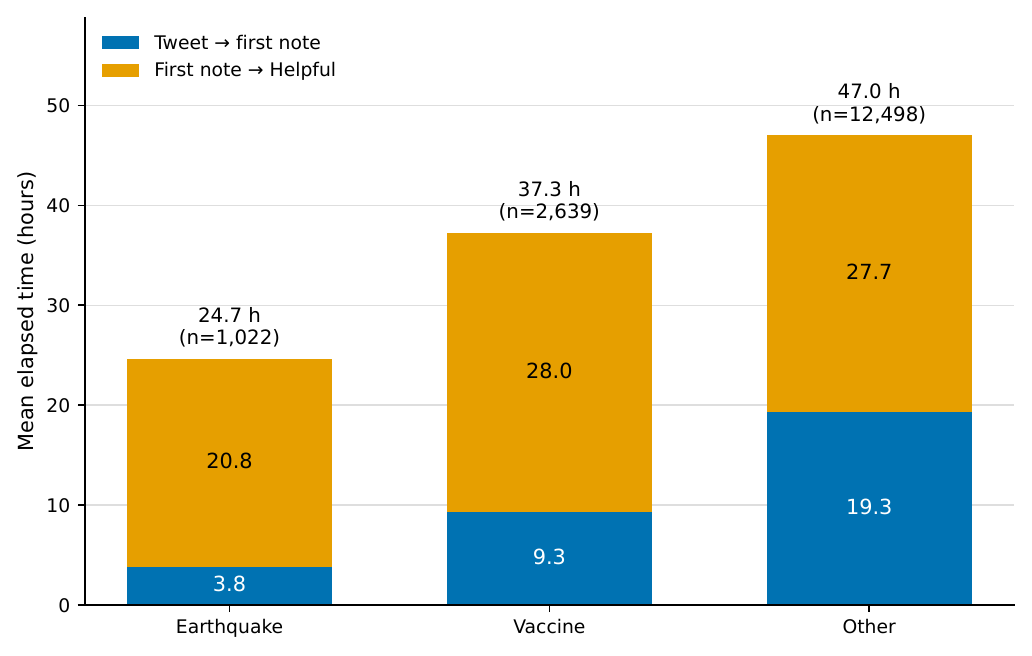}
    \caption{Mean response times from tweet publication to the first observed initial Helpful status, decomposed into tweet-to-first-note and first-note-to-Helpful intervals. All segment means are computed using the same tweets within each group for which an initial Helpful event was observed.}
    \label{fig:mean_stacked}
\end{figure}

To further examine differences in response times across the two stages, we compared mean response times using the same set of tweets with an observed initial Helpful event within each group (Fig.~\ref{fig:mean_stacked}). The mean times from posting to the first observed Helpful status were 24.67, 37.28, and 47.01 hours for Earthquake, Vaccine, and Other, respectively. In the Welch tests, the mean differences relative to Other were $-22.34$ hours for Earthquake (95\% CI: $[-25.95,-18.74]$) and $-9.73$ hours for Vaccine (95\% CI: $[-13.33,-6.13]$). Both differences were statistically significant after Holm correction (both $p<0.001$; Supplementary Table S1).

When the response time was decomposed into two stages, the mean times from posting to first note creation were 3.85 hours for Earthquake, 9.29 hours for Vaccine, and 19.31 hours for Other. The corresponding mean times from first note creation to the first observed Helpful status were 20.82, 27.98, and 27.70 hours, respectively. For the latter stage, the mean difference between Earthquake and Other was $-6.88$ hours (Holm-adjusted $p<0.001$), whereas the difference between Vaccine and Other was $0.28$ hours ($p=0.868$) and was not statistically significant. Thus, Earthquake showed shorter mean response times in both stages, whereas the difference for Vaccine was mainly observed in the stage before first note creation.

We further performed regression analyses accounting for posting times and the characteristics of original posters (Supplementary Figure S1). In the model including only posting-month fixed effects (M1) in addition to the topic indicators, the coefficients relative to Other were $-0.916$ for Earthquake and $-0.398$ for Vaccine. In the model additionally including follower counts and the number of previous tweets that had received notes (M2), the coefficients remained negative: $-0.676$ for Earthquake (95\% CI: $[-0.988,-0.365]$, $p<0.001$) and $-0.219$ for Vaccine (95\% CI: $[-0.281,-0.157]$, $p<0.001$). These results indicate that the association between the earthquake- and vaccine-related claims of interest and shorter times to first note creation remained after accounting for posting times and observable characteristics of original posters.

We further examined differences between the claims of interest and other related content within the same topic (Table~\ref{tab:within_topic}). For earthquake-related content, the median time to first note creation was 3.74 hours in the Claim group and 11.85 hours in the Topic other group, with a shorter time in the Claim group. The proportion of tweets for which an initial Helpful event was observed within 30 days was also higher in the Claim group (33.3\%) than in the Topic other group (18.6\%).

\begin{table*}[!t]
\centering
\caption{Within-topic comparison of response times and observed initial Helpful rates. Response times are reported as medians in hours. Helpful-related delays are conditional on an initial Helpful event observed within 30 days of tweet publication. The Helpful rate is measured within 30 days of tweet publication among tweets with complete 30-day follow-up.}
\label{tab:within_topic}
\begin{tabular}{l|r|rrr|r}
\hline
Group & $n_{30}$ &
$\Delta t^{TN}$ & $\Delta t^{NH}$ & $\Delta t^{TH}$ &
Helpful (\%) \\
\hline
Earthquake claim & 3,021 & 3.74 & 8.60 & 11.78 & 33.3 \\
Earthquake other & 2,748 & 11.85 & 8.94 & 22.12 & 18.6 \\
\hline
Vaccine claim & 8,835 & 7.23 & 8.07 & 14.96 & 29.3 \\
Vaccine other & 1,549 & 9.63 & 8.43 & 18.34 & 23.3 \\
\hline
\end{tabular}
\end{table*}

A similar pattern was observed for vaccine-related content, although the difference in the time to first note creation was smaller than that for earthquake-related content. In contrast, for both topics, the median times from first note creation to the first observed Helpful status were relatively similar between the Claim and Topic other groups. 
These results indicate that conspiracy-related claims about earthquakes and vaccines tend to receive faster responses from Community Notes than other content within the same topics. A higher proportion of tweets in the Claim groups also reached an observed initial Helpful status within 30 days.

\subsection*{Concentration of participants}

\begin{figure}[!t]
    \centering
    \includegraphics[width=\linewidth]{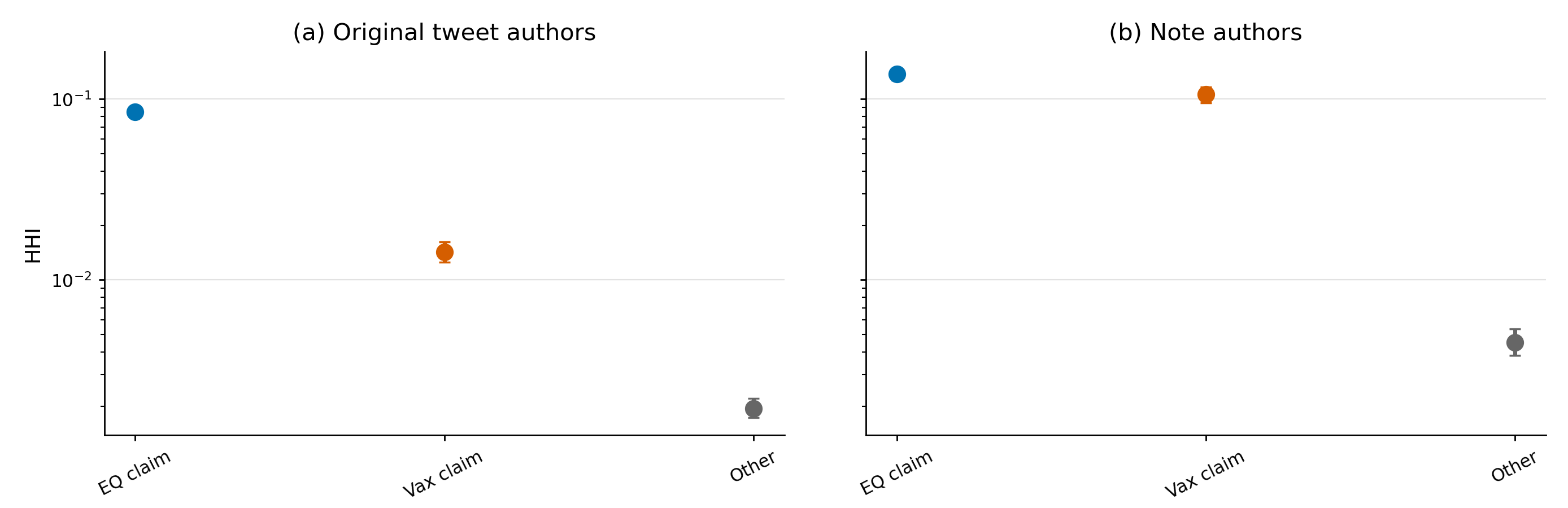}
    \caption{Concentration of participant activity across topics: (a) original tweet authors and (b) Community Notes authors. Concentration is measured using the HHI. To account for differences in sample sizes, equal-count subsampling is repeated for each topic. Markers indicate mean HHI values across subsamples, and error bars indicate the 2.5th and 97.5th percentiles of the resampling distributions.}
    \label{fig:concentration}
\end{figure}

We next compared the concentration of posting and note-writing activity across topics using the HHI calculated from equal-sized subsamples (Fig.~\ref{fig:concentration}). For original posters, the HHI was highest in Earthquake, followed by Vaccine and Other (Fig.~\ref{fig:concentration}a), indicating that posting activity in Earthquake was particularly concentrated among a small number of users.

A similar pattern was observed for note authors (Fig.~\ref{fig:concentration}b). The HHI was higher in Earthquake and Vaccine than in Other, with the highest concentration observed in Earthquake. These results indicate that both posting and note-writing activities were more concentrated for the earthquake- and vaccine-related claims of interest than for other topics, with particularly pronounced concentration in Earthquake.

\subsection*{Evidence citation and reuse}

\begin{figure}[!t]
    \centering
    \includegraphics[width=\linewidth]{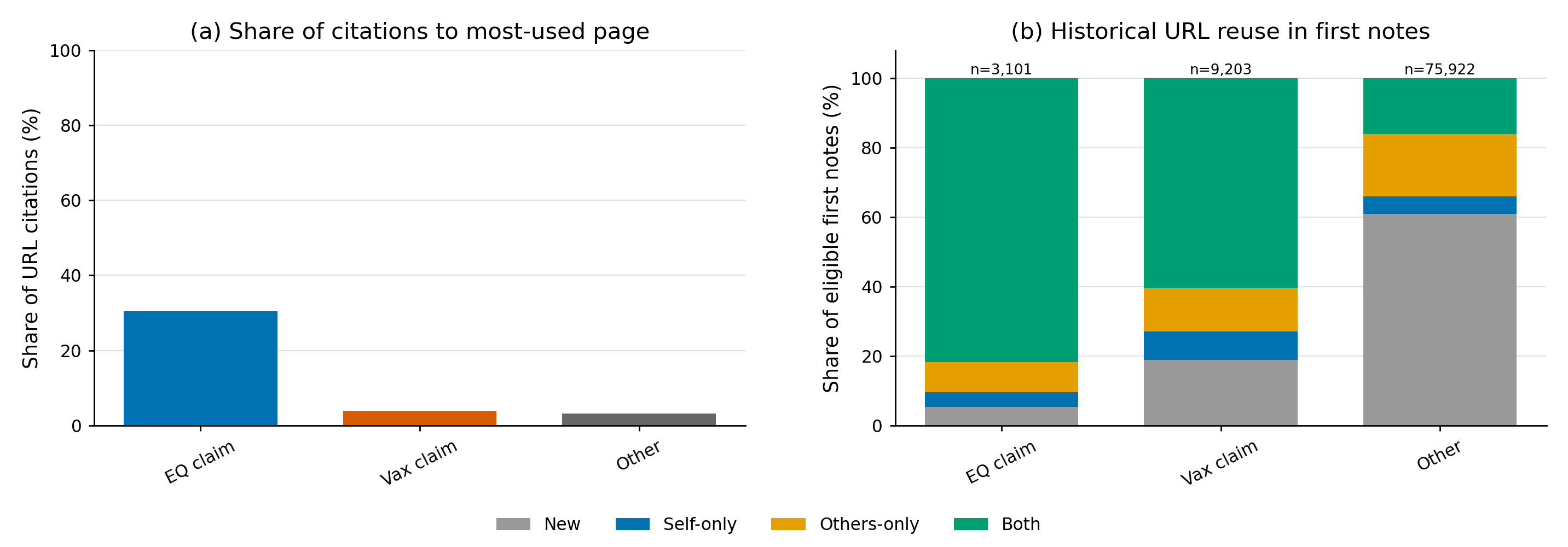}
    \caption{Concentration and historical reuse of cited URLs across topics. (a) Share of all URL citations accounted for by the most frequently cited URL in each topic. (b) Distribution of historical URL reuse categories among first notes with valid citation histories. New indicates no prior citation, Self-only indicates prior citations by the same note author, Others-only indicates prior citations by other note authors, and Both indicates prior citations by both. Prior citations are identified using information available before the original tweet was published.}
    \label{fig:evidence_reuse}
\end{figure}

We next examined the characteristics of information sources cited in notes across topics by comparing the concentration of URL citations and their prior citation histories (Fig.~\ref{fig:evidence_reuse}).

We first compared the share of all URL citations accounted for by the most frequently cited URL in each group (Fig.~\ref{fig:evidence_reuse}a). In Earthquake, the most frequently cited URL accounted for approximately 30\% of all URL citations. In contrast, the corresponding shares were approximately 4\% in Vaccine and 3\% in Other. This result indicates that citations in notes addressing the earthquake-related claims of interest were highly concentrated on a particular information source.

We then examined the prior citation histories of URLs included in the first note written for each tweet (Fig.~\ref{fig:evidence_reuse}b). In Earthquake, approximately 80\% of the notes belonged to the Both category, indicating that the cited URLs had previously been used by both the note author and other note authors. The proportion of notes in the Both category was also high in Vaccine, at approximately 60\%, whereas it was only approximately 16\% in Other. In contrast, the proportion of notes in the New category, for which no prior citations were observed, was highest in Other and lowest in Earthquake.

These results indicate that previously cited information sources tend to be reused more frequently in notes addressing earthquake- and vaccine-related claims than in notes addressing other topics. In particular, for earthquake-related claims, we observed both a high concentration of citations on a small number of URLs and the reuse of existing information sources by multiple note authors.

\subsection*{Repeated relationships between posters and note authors}

Finally, we examined repeated relationships between original posters and note authors. For each tweet, we examined whether the author of its first note had previously written a first note on another tweet by the same poster.

\begin{figure}[!t]
    \centering
    \includegraphics[width=\linewidth]
    {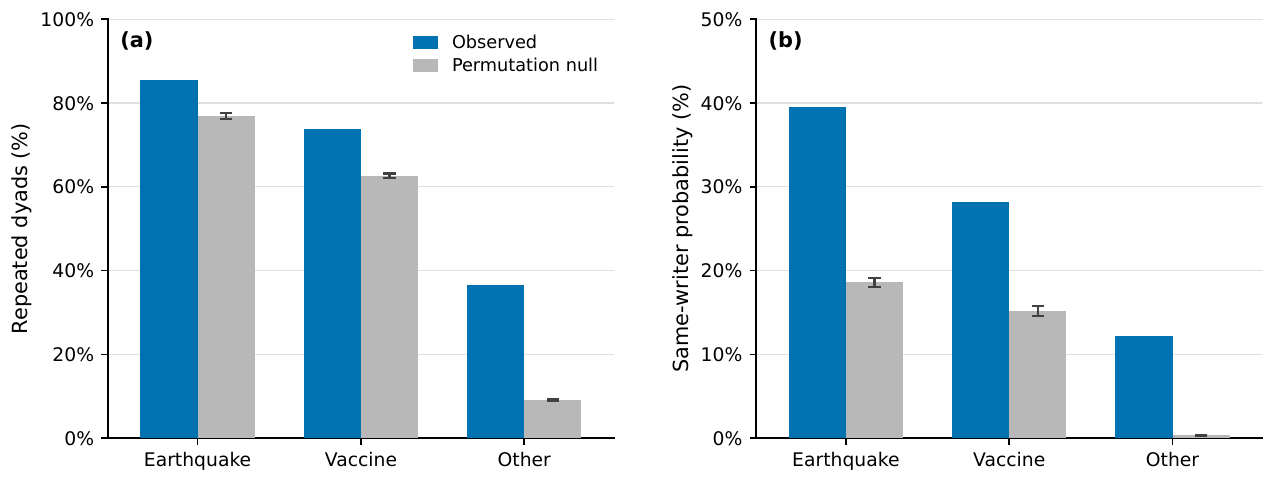}
    \caption{Repeated relationships between original posters and first-note authors. (a) Proportion of tweets from previously addressed posters that received their first note from an author who had previously addressed the same poster. (b) Probability that two distinct tweets from the same poster receive their first notes from the same author. Observed values are compared with a permutation null model that randomly permutes note authors within each topic and publication month. Error bars indicate the 2.5th and 97.5th percentiles of 200 permutations.}
    \label{fig:dyad_repetition}
\end{figure}

Among tweets from previously addressed posters, 85.5\% in Earthquake, 73.8\% in Vaccine, and 36.5\% in Other received their first note from a note author who had previously addressed the same poster (Fig.~\ref{fig:dyad_repetition}a). Compared with the permutation null model that preserved the activity levels of note authors, the observed repeated-pair rates exceeded the expected values under the null model in all groups ($p=0.005$ for each group, based on 200 permutations). Similarly, the probability that two distinct tweets by the same poster received their first notes from the same note author was higher than expected under the null model in all groups (Fig.~\ref{fig:dyad_repetition}b). These results indicate the presence of repeated relationships that cannot be explained solely by differences in participant activity as captured by the null model.

\begin{table}[!t]
\centering
\caption{Association between repeated poster--note author relationships and first-note creation delays. Median differences are calculated as repeated minus non-repeated pair delays, with 95\% confidence intervals obtained by poster-clustered bootstrapping. Regression coefficients are estimated using Eq.~\ref{eq9} with poster-clustered standard errors. Reported $p$ values are Holm-adjusted across the three topic-specific regression coefficients. All comparisons are restricted to tweets from previously addressed posters.}
\label{tab:dyad_speed}
\begin{tabular}{l r r r r }
\hline
Topic & Posters, $n$ & Median diff. (h) [95\% CI]
& $\beta$ [95\% CI] & $p_{\mathrm{Holm}}$ \\
\hline
Earthquake & 147
& $-7.24$ [$-10.25$, $-3.80$]
& $-0.634$ [$-1.050$, $-0.217$]
& $0.00288$ \\
Vaccine & 662
& $-9.70$ [$-10.76$, $-8.44$]
& $-0.531$ [$-0.632$, $-0.430$]
& $9.81\times10^{-25}$ \\
Other & 5,824
& $-6.49$ [$-7.44$, $-5.50$]
& $-0.419$ [$-0.495$, $-0.343$]
& $1.31\times10^{-26}$ \\
\hline
\end{tabular}
\end{table}

We next examined the association between repeated relationships and first-note creation delays (Table~\ref{tab:dyad_speed}). Among tweets from previously addressed posters, the median delays for non-repeated and repeated pairs were 10.28 and 3.05 hours in Earthquake, 15.02 and 5.32 hours in Vaccine, and 15.47 and 8.97 hours in Other, respectively. In all three groups, repeated pairs exhibited shorter first-note creation delays, with the bootstrap confidence intervals for the median differences excluding zero.

This negative association remained after accounting for publication month and prior activity in the regression analysis (all Holm-adjusted $p<0.01$; Table~\ref{tab:dyad_speed}). To examine whether the strength of this association differed across topics, we estimated a pooled regression model including interactions between topic and repeated relationships. The interaction coefficients relative to Other were $-0.379$ for Earthquake (95\% CI: [$-0.707$, $-0.050$], Holm-adjusted $p=0.024$) and $-0.295$ for Vaccine (95\% CI: [$-0.404$, $-0.185$], Holm-adjusted $p<0.001$). These results indicate that the negative association between repeated relationships and first-note creation delays was stronger for the earthquake- and vaccine-related claims of interest than for other topics.

\section*{Discussion}

In this study, we analyzed Japanese-language Community Notes to examine response times and patterns of participant activity in addressing conspiracy-related claims about earthquakes and vaccines. We found that the times to first note creation and the first observed Helpful status were shorter for these claims than for other topics. Furthermore, even within the same topics, responses to conspiracy-related claims were faster than those to other related content. These findings indicate that Community Notes can respond rapidly to conspiracy-related claims.

This finding complements previous research on political disagreement and consensus building in Community Notes. Community Notes emphasizes agreement among contributors with different rating patterns, and previous studies have suggested that notes addressing politically divisive content are less likely to reach Helpful status \cite{allen2022birds,BouchaudRamaciotti2026}. Our findings extend this line of research by showing that conspiracy-related claims about earthquakes and vaccines can receive relatively rapid responses and exhibit higher observed rates of initial Helpful status. These patterns may be related to how readily the claims can be verified and how easily supporting evidence can be shared among contributors. However, conspiracy-related claims can also be linked to political positions, and whether consensus is easier to reach for such claims requires further investigation.

An important implication of this study is that the posting of conspiracy-related claims and the correction activities in response to them may be repeated among particular participants, suggesting a degree of routinization. Indeed, for the earthquake- and vaccine-related claims of interest, the activities of both original posters and note authors were concentrated among a relatively small number of users. Furthermore, the same combinations of original posters and note authors were repeatedly observed, and their frequencies exceeded the expected values under the activity-preserving null model. Repeated poster--note author relationships were associated with shorter first-note creation delays, even after accounting for publication month and prior activity. This association was particularly pronounced for the earthquake- and vaccine-related claims of interest. Similar patterns of repetition were observed in the use of information sources. In particular, for earthquake-related claims, citations were concentrated on a small number of URLs, and previously cited information sources were repeatedly used. These findings suggest that repeated correction activities involving particular participants and information sources may be associated with rapid note creation.

Such repeated patterns of activity also have implications for improving the efficiency of Community Notes. Recent studies have explored ways to automate and improve the efficiency of correction activities, including LLM-based note generation and the retrieval and recommendation of supporting evidence \cite{Li2025Scaling,Wu2026Beyond,Fu2026EvoNote}. The reuse of existing notes and collaboration with experts have also been proposed to improve the efficiency of correction activities \cite{Augenstein2026Promises}. Given the repeated patterns of activity observed in this study, existing notes and previously cited information sources could be used to detect similar claims and support the creation of new notes.

The social context in Japan may also be relevant to our findings. In Japan, conspiracy narratives such as claims of artificial earthquakes appear during disasters. Previous research on Community Notes following the Noto Peninsula earthquake has also reported the presence of such content \cite{ChujyoEtAl2025Noto}. The present study extends this line of research by examining response times and patterns of participant activity in addressing conspiracy-related claims using data that are not limited to a particular disaster. However, previous studies have suggested that the consumption of conspiracy-related information and the formation of conspiracy beliefs are related to the characteristics of social media platforms and their social contexts \cite{Cinelli2022ConspiracyPlatforms,Theocharis2023Platforms}. Therefore, cross-country comparisons are needed to examine whether the response times and repeated patterns of activity observed in this study also apply to other language communities and different types of conspiracy-related claims.

Finally, this study has several limitations. First, our analysis was limited to posts that received Japanese-language notes and for which information on the original tweets was available. Therefore, our findings do not indicate the probability that conspiracy-related claims receive a response across all posts. Second, we used an LLM to identify conspiracy-related claims based on a broad operational definition and did not independently verify the veracity of individual posts. Third, the timing of Helpful status was based on the first non-NMR status and thus does not fully capture subsequent status changes or the actual timing of note display. Moreover, the association between repeated relationships and response times does not imply a causal effect. Given these limitations, future research should examine the conditions under which rapid correction activities emerge through comparisons across countries and languages, as well as further analyses of participants' activity histories and the reuse of information sources.

Our findings suggest that rapid responses to conspiracy-related claims about earthquakes and vaccines may be accompanied by recurrent patterns of contributor activity and information source reuse. Understanding how these patterns emerge may inform the development of more timely community-based fact-checking systems.

\backmatter

\section*{Data availability}
The Community Notes data analyzed in this study are publicly available from \url{https://communitynotes.x.com/guide/en/under-the-hood/download-data}. The post IDs included in these files can be used to repeat the data collection via the X API for posts that remain accessible.

\section*{Code availability}
The code used in this study will be made publicly available upon publication.

\section*{Funding}
This work was supported by JSPS KAKENHI Grant Number JP24K20899 and by the Japan Science and Technology Agency (JST) under ERATO Grant Number JPMJER2502.

\section*{Author contributions}

M.C. conceived the study.
M.C. and K.O. conducted the analyses.
M.C. analysed the results.
M.C., K.O. and F.T. wrote and reviewed the manuscript.

\section*{Competing interests}
The authors declare no competing interests.

\section*{Supplementary information}
The Supplementary Information contains detailed results of pairwise Welch tests, adjusted regression estimates for first-note creation delays, and the full prompt used for the LLM-based classification of Community Notes.

\bibliography{reference}

@article{Lazer2018FakeNews,
  author = {Lazer, David M. J. and Baum, Matthew A. and Benkler, Yochai and Berinsky, Adam J. and Greenhill, Kelly M. and Menczer, Filippo and Metzger, Miriam J. and Nyhan, Brendan and Pennycook, Gordon and Rothschild, David and Schudson, Michael and Sloman, Steven A. and Sunstein, Cass R. and Thorson, Emily A. and Watts, Duncan J. and Zittrain, Jonathan L.},
  title = {The science of fake news},
  journal = {Science},
  volume = {359}, number = {6380}, pages = {1094--1096}, year = {2018},
  doi = {10.1126/science.aao2998}
}

@article{Vosoughi2018Spread,
  author = {Vosoughi, Soroush and Roy, Deb and Aral, Sinan},
  title = {The spread of true and false news online},
  journal = {Science}, volume = {359}, number = {6380},
  pages = {1146--1151}, year = {2018}, doi = {10.1126/science.aap9559}
}

@article{Loomba2021VaccineMisinformation,
  author = {Loomba, Sahil and de Figueiredo, Alexandre and Piatek, Simon J. and de Graaf, Kristen and Larson, Heidi J.},
  title = {Measuring the impact of {COVID-19} vaccine misinformation on vaccination intent in the {UK} and {USA}},
  journal = {Nature Human Behaviour}, volume = {5}, pages = {337--348},
  year = {2021}, doi = {10.1038/s41562-021-01056-1}
}

@article{Slaughter2025CommunityNotes,
  author = {Slaughter, Isaac and Peytavin, Axel and Ugander, Johan and Saveski, Martin},
  title = {Community notes reduce engagement with and diffusion of false information online},
  journal = {Proceedings of the National Academy of Sciences},
  volume = {122}, number = {38}, pages = {e2503413122}, year = {2025},
  doi = {10.1073/pnas.2503413122}
}

@article{Chuai2026CommunityNotes,
  author = {Chuai, Yuwei and Pilarski, Moritz and Renault, Thomas and Restrepo-Amariles, David and Troussel-Cl{\'e}ment, Aurore and Lenzini, Gabriele and Pr{\"o}llochs, Nicolas},
  title = {Community-based fact-checking reduces the spread of misleading posts on {X} (formerly {Twitter})},
  journal = {Nature Communications}, volume = {17}, pages = {4070}, year = {2026},
  doi = {10.1038/s41467-026-72597-0}
}

@article{BouchaudRamaciotti2026,
  author = {Bouchaud, Paul and Ramaciotti, Pedro},
  title = {Community Notes undermoderate polarizing content by design creating risks in electoral processes},
  journal = {Science Advances}, volume = {12}, number = {27},
  pages = {eaee6932}, year = {2026}, doi = {10.1126/sciadv.aee6932}
}

@article{SolovevProellochs2025,
  author = {Solovev, Kirill and Pr{\"o}llochs, Nicolas},
  title = {References to unbiased sources increase the helpfulness of community fact-checks},
  journal = {Scientific Reports}, volume = {15}, pages = {25749},
  year = {2025}, doi = {10.1038/s41598-025-09372-6}
}

@article{Douglas2017Conspiracy,
  author = {Douglas, Karen M. and Sutton, Robbie M. and Cichocka, Aleksandra},
  title = {The psychology of conspiracy theories},
  journal = {Current Directions in Psychological Science},
  volume = {26}, number = {6}, pages = {538--542}, year = {2017},
  doi = {10.1177/0963721417718261}
}

@article{vanProoijenDouglas2017Crisis,
  author = {van Prooijen, Jan-Willem and Douglas, Karen M.},
  title = {Conspiracy theories as part of history: The role of societal crisis situations},
  journal = {Memory Studies}, volume = {10}, number = {3},
  pages = {323--333}, year = {2017}, doi = {10.1177/1750698017701615}
}

@inproceedings{ChujyoEtAl2025Noto,
  title={Community Notes for Preventing the Spread of Misinformation After the Noto Peninsula Earthquake in Japan},
  author={Chujyo, Masaki and Lim, Dongwoo and Tanaka, Mikihito and Toriumi, Fujio},
  booktitle={Companion Proceedings of the ACM on Web Conference 2025},
  pages={938--941},
  year={2025}
}

@article{Skafle2022VaccineReview,
  author = {Skafle, Ingjerd and Nordahl-Hansen, Anders
            and Quintana, Daniel S. and Wynn, Rolf
            and Gabarron, Elia},
  title = {Misinformation About COVID-19 Vaccines
           on Social Media: Rapid Review},
  journal = {Journal of Medical Internet Research},
  volume = {24},
  number = {8},
  pages = {e37367},
  year = {2022},
  doi = {10.2196/37367}
}

@article{erokhin2024earthquake,
  title={Earthquake conspiracy discussion on Twitter},
  author={Erokhin, Dmitry and Komendantova, Nadejda},
  journal={Humanities and Social Sciences Communications},
  volume={11},
  number={454},
  year={2024},
  publisher={Springer Science and Business Media LLC}
}

@article{Drolsbach2024Trust,
  author = {Drolsbach, Chiara Patricia and
            Solovev, Kirill and
            Pröllochs, Nicolas},
  title = {Community Notes Increase Trust in
           Fact-Checking on Social Media},
  journal = {PNAS Nexus},
  volume = {3},
  number = {7},
  pages = {pgae217},
  year = {2024},
  doi = {10.1093/pnasnexus/pgae217}
}

@inproceedings{Pilarski2024Snoping,
  author = {Pilarski, Moritz and
            Solovev, Kirill Olegovich and
            Pröllochs, Nicolas},
  title = {Community Notes vs. Snoping:
           How the Crowd Selects Fact-Checking
           Targets on Social Media},
  booktitle = {Proceedings of the International
               AAAI Conference on Web and
               Social Media},
  volume = {18},
  number = {1},
  pages = {1262--1275},
  year = {2024},
  doi = {10.1609/icwsm.v18i1.31387}
}

@article{Gao2025Crowdchecking,
  author = {Gao, Yang and
            Zhang, Maggie Mengqing and
            Rui, Huaxia},
  title = {Can Crowdchecking Curb Misinformation?
           Evidence from Community Notes},
  journal = {Information Systems Research},
  year = {2025},
  note = {Published online November 17, 2025},
  doi = {10.1287/isre.2024.1609}
}

@article{Ecker2022Misinformation,
  author = {Ecker, Ullrich K. H. and
            Lewandowsky, Stephan and
            Cook, John and
            Schmid, Philipp and
            Fazio, Lisa K. and
            Brashier, Nadia and
            Kendeou, Panayiota and
            Vraga, Emily K. and
            Amazeen, Michelle A.},
  title = {The Psychological Drivers of Misinformation
           Belief and Its Resistance to Correction},
  journal = {Nature Reviews Psychology},
  volume = {1},
  pages = {13--29},
  year = {2022},
  doi = {10.1038/s44159-021-00006-y}
}

@article{WalterTukachinsky2020Correction,
  author = {Walter, Nathan and Tukachinsky, Riva},
  title = {A Meta-Analytic Examination of the Continued
           Influence of Misinformation in the Face of
           Correction: How Powerful Is It, Why Does It
           Happen, and How to Stop It?},
  journal = {Communication Research},
  volume = {47},
  number = {2},
  pages = {155--177},
  year = {2020},
  doi = {10.1177/0093650219854600}
}

@inproceedings{Lim2024ArtificialEarthquake,
  author={Lim, Dongwoo and Toriumi, Fujio and Tanaka, Mikihito},
  booktitle={2024 IEEE International Conference on Big Data (BigData)}, 
  title={Revealing Patterns in Artificial Earthquake Misinformation: Detecting Stubborn Conspiracy Adherents through Social Media Analysis in Japan}, 
  year={2024},
  volume={},
  number={},
  pages={2983-2988},
  doi={10.1109/BigData62323.2024.10825850}
}

@article{ErokhinKomendantova2023Bots,
  author = {Erokhin, Dmitry and Komendantova, Nadejda},
  title = {The Role of Bots in Spreading Conspiracies: Case Study of Discourse about Earthquakes on Twitter},
  journal = {International Journal of Disaster Risk Reduction},
  volume = {92},
  pages = {103740},
  year = {2023},
  doi = {10.1016/j.ijdrr.2023.103740}
}

@article{Dallo2023EarthquakeMisinformation,
  author = {Dallo, Irina and Elroy, Or and Fallou, Laure and Komendantova, Nadejda and Yosipof, Abraham},
  title = {Dynamics and Characteristics of Misinformation Related to Earthquake Predictions on Twitter},
  journal = {Scientific Reports},
  volume = {13},
  pages = {13391},
  year = {2023},
  doi = {10.1038/s41598-023-40399-9}
}

@article{Erokhin2022COVIDConspiracies,
  author = {Erokhin, Dmitry and Yosipof, Abraham and Komendantova, Nadejda},
  title = {{COVID-19} Conspiracy Theories Discussion on Twitter},
  journal = {Social Media + Society},
  volume = {8},
  number = {4},
  pages = {20563051221126051},
  year = {2022},
  doi = {10.1177/20563051221126051}
}

@article{Cinelli2022ConspiracyPlatforms,
  author = {Cinelli, Matteo and Etta, Gabriele and Avalle, Michele and Quattrociocchi, Alessandro and Di Marco, Niccol\`o and Valensise, Carlo and Galeazzi, Alessandro and Quattrociocchi, Walter},
  title = {Conspiracy Theories and Social Media Platforms},
  journal = {Current Opinion in Psychology},
  volume = {47},
  pages = {101407},
  year = {2022},
  doi = {10.1016/j.copsyc.2022.101407}
}

@article{Pertwee2022Uncertainty,
  author = {Pertwee, Ed and Simas, Clarissa and Larson, Heidi J.},
  title = {An Epidemic of Uncertainty: Rumors, Conspiracy Theories and Vaccine Hesitancy},
  journal = {Nature Medicine},
  volume = {28},
  pages = {456--459},
  year = {2022},
  doi = {10.1038/s41591-022-01728-z}
}

@article{Jennings2021VaccineHesitancy,
  author = {Jennings, Will and Stoker, Gerry and Bunting, Hannah and Valgar\dh{}sson, Viktor Orri and Gaskell, Jen and Devine, Daniel and Mills, Melinda C.},
  title = {Lack of Trust, Conspiracy Beliefs, and Social Media Use Predict {COVID-19} Vaccine Hesitancy},
  journal = {Vaccines},
  volume = {9},
  number = {6},
  pages = {593},
  year = {2021},
  doi = {10.3390/vaccines9060593}
}

@article{RomerJamieson2022ConspiratorialThinking,
  author = {Romer, Daniel and Jamieson, Kathleen Hall},
  title = {Conspiratorial Thinking as a Precursor to Opposition to {COVID-19} Vaccination in the {US}: A Multi-Year Study from 2018 to 2021},
  journal = {Scientific Reports},
  volume = {12},
  pages = {18632},
  year = {2022},
  doi = {10.1038/s41598-022-22014-5}
}

@article{Theocharis2023Platforms,
  author = {Theocharis, Yannis and Cardenal, Ana and Jin, Soyeon and Aalberg, Toril and Hopmann, David Nicolas and Str\"omb\"ack, Jesper and Castro, Laia and Esser, Frank and Van Aelst, Peter and de Vreese, Claes and Corbu, Nicoleta and Koc-Michalska, Karolina and Matthes, Joerg and Schemer, Christian and Sheafer, Tamir and Splendore, Sergio and Stanyer, James and St\k{e}pi\'{n}ska, Agnieszka and \v{S}t\v{e}tka, V\'{a}clav},
  title = {Does the Platform Matter? Social Media and {COVID-19} Conspiracy Theory Beliefs in 17 Countries},
  journal = {New Media \& Society},
  volume = {25},
  number = {12},
  pages = {3412--3437},
  year = {2023},
  doi = {10.1177/14614448211045666}
}

@article{chuai2024did,
  title={Did the roll-out of community notes reduce engagement with misinformation on X/Twitter?},
  author={Chuai, Yuwei and Tian, Haoye and Pr{\"o}llochs, Nicolas and Lenzini, Gabriele},
  journal={Proceedings of the ACM on human-computer interaction},
  volume={8},
  number={CSCW2},
  pages={1--52},
  year={2024},
  publisher={ACM, New York, NY, USA}
}

@article{Allen2024VaccineNotes,
  title={Characteristics of X (formerly Twitter) Community Notes addressing COVID-19 vaccine misinformation},
  author={Allen, Matthew R and Desai, Nimit and Namazi, Aiden and Leas, Eric and Dredze, Mark and Smith, Davey M and Ayers, John W},
  journal={JAMA},
  volume={331},
  number={19},
  pages={1670--1672},
  year={2024}
}

@article{Li2025Scaling,
  author = {Li, Haiwen and De, Soham and Revel, Manon
    and Haupt, Andreas and Miller, Brad
    and Coleman, Keith and Baxter, Jay
    and Saveski, Martin and Bakker, Michiel A.},
  title = {Scaling Human Judgment in Community Notes with LLMs},
  journal = {Journal of Online Trust and Safety},
  volume = {3},
  number = {1},
  year = {2025},
  doi = {10.54501/jots.v3i1.255}
}

@inproceedings{Wu2026Beyond,
  author = {Wu, Jiaying and Fu, Zihang
    and Wang, Haonan and Li, Fanxiao
    and Guo, Jiafeng and Nakov, Preslav
    and Kan, Min-Yen},
  title = {Beyond the Crowd: LLM-Augmented Community Notes
    for Governing Health Misinformation},
  booktitle = {Proceedings of the 64th Annual Meeting
    of the Association for Computational Linguistics
    (Volume 1: Long Papers)},
  pages = {5152--5171},
  year = {2026},
  doi = {10.18653/v1/2026.acl-long.233}
}

@inproceedings{Fu2026EvoNote,
  author = {Fu, Zihang and Li, Fanxiao
    and Gu, Jianyang and Wang, Haonan
    and Nakov, Preslav and Hooi, Bryan
    and Kan, Min-Yen and Wu, Jiaying},
  title = {Better with Experience: Self-Evolving LLM Agents
    for Evidence-Grounded Health Community Notes},
  booktitle = {Findings of the Association
    for Computational Linguistics: EMNLP 2026},
  pages = {2924--2961},
  year = {2026},
  url = {https://aclanthology.org/2026.findings-emnlp.142/}
}

@article{Augenstein2026Promises,
author = {Isabelle Augenstein  and Michiel A. Bakker  and Tanmoy Chakraborty  and David Corney  and Emilio Ferrara  and Iryna Gurevych  and Scott Hale  and Eduard Hovy  and Heng Ji  and Irene Larraz  and Filippo Menczer  and Preslav Nakov  and Paolo Papotti  and Dhruv Sahnan  and Greta Warren  and Giovanni Zagni },
title = {Promises and pitfalls of community moderation on social media},
journal = {Proceedings of the National Academy of Sciences},
volume = {123},
number = {48},
pages = {e2518033123},
year = {2026},
doi = {10.1073/pnas.2518033123},
URL = {https://www.pnas.org/doi/abs/10.1073/pnas.2518033123},
eprint = {https://www.pnas.org/doi/pdf/10.1073/pnas.2518033123}
}

@article{kozyreva2024toolbox,
  title={Toolbox of individual-level interventions against online misinformation},
  author={Kozyreva, Anastasia and Lorenz-Spreen, Philipp and Herzog, Stefan M and Ecker, Ullrich KH and Lewandowsky, Stephan and Hertwig, Ralph and Ali, Ayesha and Bak-Coleman, Joe and Barzilai, Sarit and Basol, Melisa and others},
  journal={Nature Human Behaviour},
  volume={8},
  number={6},
  pages={1044--1052},
  year={2024},
  publisher={Nature Publishing Group UK, London}
}

@article{del2016spreading,
  title={The spreading of misinformation online},
  author={Del Vicario, Michela and Bessi, Alessandro and Zollo, Fabiana and Petroni, Fabio and Scala, Antonio and Caldarelli, Guido and Stanley, H Eugene and Quattrociocchi, Walter},
  journal={Proceedings of the national academy of Sciences},
  volume={113},
  number={3},
  pages={554--559},
  year={2016},
  publisher={National Academy of Sciences}
}

@article{wu2019misinformation,
  title={Misinformation in social media: definition, manipulation, and detection},
  author={Wu, Liang and Morstatter, Fred and Carley, Kathleen M and Liu, Huan},
  journal={ACM SIGKDD explorations newsletter},
  volume={21},
  number={2},
  pages={80--90},
  year={2019},
  publisher={ACM, New York, NY, USA}
}

@inproceedings{prollochs2022community,
  title={Community-based fact-checking on Twitter’s Birdwatch platform},
  author={Pr{\"o}llochs, Nicolas},
  booktitle={Proceedings of the International AAAI Conference on Web and Social Media},
  volume={16},
  pages={794--805},
  year={2022}
}

@article{drolsbach2023diffusion,
  title={Diffusion of community fact-checked misinformation on Twitter},
  author={Drolsbach, Chiara Patricia and Pr{\"o}llochs, Nicolas},
  journal={Proceedings of the ACM on Human-Computer Interaction},
  volume={7},
  number={CSCW2},
  pages={1--22},
  year={2023},
  publisher={ACM, New York, NY, USA}
}

@inproceedings{allen2022birds,
  title={Birds of a feather don’t fact-check each other: Partisanship and the evaluation of news in Twitter’s Birdwatch crowdsourced fact-checking program},
  author={Allen, Jennifer and Martel, Cameron and Rand, David G},
  booktitle={Proceedings of the 2022 CHI conference on human factors in computing systems},
  pages={1--19},
  year={2022}
}

@inproceedings{saeed2022crowdsourced,
  title={Crowdsourced fact-checking at Twitter: How does the crowd compare with experts?},
  author={Saeed, Mohammed and Traub, Nicolas and Nicolas, Maelle and Demartini, Gianluca and Papotti, Paolo},
  booktitle={Proceedings of the 31st ACM international conference on information \& knowledge management},
  pages={1736--1746},
  year={2022}
}

@inproceedings{borenstein2025can,
  title={Can community notes replace professional fact-checkers?},
  author={Borenstein, Nadav and Warren, Greta and Elliott, Desmond and Augenstein, Isabelle},
  booktitle={Proceedings of the 63rd Annual Meeting of the Association for Computational Linguistics (Volume 2: Short Papers)},
  pages={535--552},
  year={2025}
}

@article{renault2025republicans,
  title={Republicans are flagged more often than Democrats for sharing misinformation on X’s Community Notes},
  author={Renault, Thomas and Mosleh, Mohsen and Rand, David G},
  journal={Proceedings of the National Academy of Sciences},
  volume={122},
  number={25},
  pages={e2502053122},
  year={2025},
  publisher={National Academy of Sciences}
}

@inproceedings{de2025supernotes,
  title={Supernotes: Driving consensus in crowd-sourced fact-checking},
  author={De, Soham and Bakker, Michiel A and Baxter, Jay and Saveski, Martin},
  booktitle={Proceedings of the ACM on Web Conference 2025},
  pages={3751--3761},
  year={2025}
}

@inproceedings{lloyd2026beyond,
  title={Beyond community notes: a framework for understanding and building crowdsourced context systems for social media},
  author={Lloyd, Travis and Nguyen, Tung and Levy, Karen and Naaman, Mor},
  booktitle={Proceedings of the 2026 CHI Conference on Human Factors in Computing Systems},
  pages={1--17},
  year={2026}
}

@inproceedings{chuai2026consensus,
  title={Consensus stability of community notes on X},
  author={Chuai, Yuwei and Lenzini, Gabriele and Pr{\"o}llochs, Nicolas},
  booktitle={Proceedings of the ACM Web Conference 2026},
  pages={8885--8896},
  year={2026}
}

@article{vraga2025understanding,
  title={Understanding the strengths and limitations of community-based responses to misinformation},
  author={Vraga, Emily K},
  journal={Proceedings of the National Academy of Sciences},
  volume={122},
  number={48},
  pages={e2524004122},
  year={2025},
  publisher={National Academy of Sciences}
}

@inproceedings{razuvayevskaya2026truth,
  title={Truth with a Twist: The Rhetoric of Persuasion in Professional vs. Community-Authored Fact-Checks},
  author={Razuvayevskaya, Olesya and Bontcheva, Kalina},
  booktitle={Proceedings of the ACM Web Conference 2026},
  pages={8677--8680},
  year={2026}
}

@inproceedings{bobek2026community,
  title={Community Fact-Checks Do Not Break Follower Loyalty},
  author={Bobek, Michelle and Pr{\"o}llochs, Nicolas},
  booktitle={Proceedings of the ACM Web Conference 2026},
  pages={9113--9124},
  year={2026}
}

@article{fraxanet2024unpacking,
  title={Unpacking polarization: Antagonism and alignment in signed networks of online interaction},
  author={Fraxanet, Emma and Pellert, Max and Schweighofer, Simon and G{\'o}mez, Vicen{\c{c}} and Garcia, David},
  journal={PNAS nexus},
  volume={3},
  number={12},
  pages={pgae276},
  year={2024},
  publisher={Oxford University Press, US}
}

\end{document}